\documentclass{article}

\usepackage[final,dblblindworkshop]{neurips_2026}
\workshoptitle{Integrating Generative and Experimental Platforms for Biomolecular Design}
\usepackage[utf8]{inputenc}
\usepackage[T1]{fontenc}
\usepackage{url}
\usepackage{booktabs}
\usepackage{amsfonts}
\usepackage{amsmath}
\usepackage{microtype}
\usepackage{graphicx}
\usepackage{subcaption}
\usepackage{xcolor}
\usepackage{placeins}
\newif\ifaudit\auditfalse
\newcommand{\chg}[1]{\ifaudit\textcolor{red}{#1}\else#1\fi}
\newcommand{\chgcolor}{\ifaudit\color{red}\fi}
\newcommand{\chgcaption}{\ifaudit\captionsetup{labelfont={color=red},textfont={color=red}}\fi}
\newif\ifrevmark\revmarkfalse
\newcommand{\rev}[1]{\ifrevmark\textcolor{red}{#1}\else#1\fi}
\newcommand{\revcolor}{\ifrevmark\color{red}\fi}
\newcommand{\revcaption}{\ifrevmark\captionsetup{labelfont={color=red},textfont={color=red}}\fi}
\usepackage[hidelinks]{hyperref}

\title{Developability-Guided Antibody Design Using FlashTAP}

\author{%
  Rebonto Haque \quad Isaac Ellmen \quad Nele P. Quast \quad Charlotte M. Deane\thanks{Corresponding author. Code: \url{https://github.com/Rebonto25/developability-guided-antibody-design}.} \\
  Department of Statistics, University of Oxford \\
  \texttt{\{rebonto.haque, isaac.ellmen, nele.quast, charlotte.deane\}@stats.ox.ac.uk}
}

\begin{document}

\maketitle

\begin{abstract}
Antibody design usually treats developability as a filter rather than an optimisation objective. This means designs which may otherwise have ideal binding properties might still be rejected due to developability issues. We integrate FlashTAP, a differentiable predictor for four classical developability metrics, at three inference-time intervention points: post-hoc repair, \rev{fixed-backbone inverse folding and de novo backbone hallucination}. \chg{On a fixed 34-antibody panel carrying 71 native classical-TAP risk flags, post-hoc repair cleared up to 85\% of them with the whole Fv mutable and up to 38\% with only the framework mutable. Steering a diffusion-based inverse-folding model with developability gradients doubled the flags it cleared, from 15\% to 32\%, \rev{at little cost to} fold consistency and naturalness. In de novo design, guidance cut the mean flag count of hallucinated backbones by 58\% per design.} \rev{Combining guidance with repair left all 34 accepted PD-L1 designs TAP-clean, against 17 of 23 for unguided, unrepaired Germinal, at half the GPU time per clean design.} Overall, we show that developability-driven guidance can be used to directly optimise antibody sequences at various stages of the design pipeline.
\end{abstract}

\section{Introduction}

Antibodies are adaptive immune proteins which bind virtually any target with high specificity and affinity \citep{chiu_antibody_2019}, making them a major class of therapeutics \citep{crescioli_antibodies_2025}. Binding is mediated by the variable fragment (Fv), formed by a paired heavy and light chain. It consists of three hypervariable complementarity-determining regions (CDRs), which contact the target, and four more conserved framework regions (FRs).

Therapeutic antibody development proceeds in two stages. \emph{Hit discovery} finds binders, and \emph{hit-to-lead optimisation} develops them into leads with acceptable \chg{developability} \citep{jarasch_developability_2015} measured by properties such as solubility, stability, immunogenicity, manufacturability, specificity and storability \citep{raybould_therapeutic_2022}. Computational antibody design targets the first stage, with hallucination-based \citep{pacesa_one-shot_2025,mille-fragoso_efficient_2026} and structure-conditioned \citep{mahajan_hallucinating_2022} methods typically optimising for binding or fold quality. Developability is often a downstream filter, evaluated once candidates exist, though optimising language-model naturalness has been shown to improve it indirectly \citep{mille-fragoso_efficient_2026}.

\rev{The Therapeutic Antibody Profiler (TAP) \citep{raybould_five_2019,raybould_therapeutic_2022} is a widely used computational scorer to measure developability. It predicts the Fv structure and derives five properties that distinguish clinical-stage antibodies from the general repertoire: patches of surface hydrophobicity (PSH), positive and negative surface charge (PPC, PNC), Fv charge symmetry (SFvCSP), and total CDR length. Candidates are ``flagged'' amber outside the 5th to 95th percentile range of each metric among clinical-stage antibodies, and red beyond its extremes. TAP's integrated structure-prediction step makes repeated evaluation inside an optimisation loop expensive, so TAP is normally applied after a sequence has been proposed rather than as a continuously evaluated objective.}

\rev{FlashABB \citep{ellmen_modelling_2026} predicts antibody backbones faster than antibody language models embed sequences, so structure can be generated on the fly at negligible cost. The authors also release FlashTAP, which passes the predicted backbone to an inverse-folding model finetuned to regress four of TAP's five metrics (PSH, PPC, PNC, SFvCSP). Ablating the molecular-dynamics refinement and physics-based calculations makes these predictions fast and differentiable with respect to a sequence.}

\rev{In this paper, we use a developability objective as an inference-time steering signal on frozen generative models at three increasingly early stages of design: post-hoc repair, fixed-backbone inverse folding, and de novo backbone hallucination. Post-hoc repair removes most flags, fewer when the CDRs are held fixed to protect the paratope. Steering inverse-folding sampling gives similar reductions at a much lower cost to naturalness and fold preservation. Steering backbone hallucination halves the flags present at the design stage, and following it with repair left every accepted PD-L1 design TAP-clean at half the GPU time per clean design.}

\section{Methods}
\label{sec:methods_overview}

We apply FlashTAP at three points of design: post-hoc repair, fixed-backbone inverse folding, and de novo backbone hallucination.

\paragraph{Post-hoc sequence repair.}
This is the most direct use of FlashTAP, editing a sequence with no external generative model. We
exploit \chg{its} gradients for a guided search, and
speed for a random search.

\textbf{Gradient-ranked combinatorial repair (GRCR).} GRCR searches for substitutions that reduce
a per-sequence objective, $J_{\mathrm{GRCR}}$, which penalises each of FlashTAP's four metrics
until it clears its flag threshold \citep{ellmen_modelling_2026} by a set buffer $d$. A metric
that has only marginally cleared its threshold therefore still contributes. The penalty is
squared, weakening smoothly as the buffer is approached. With $[z]_+=\max(0,z)$,
\begin{equation}
\chg{J_{\mathrm{GRCR}}(v)=\sum_{m\in\{\mathrm{PSH,PPC,PNC,SFvCSP}\}}
\omega_m[d-\mu_m(v_m)]_+^2,}
\label{eq:intro_GRCR_objective}
\end{equation}
where $v_m$ is the value of metric $m$ for the current sequence, $\mu_m(v_m)$ is its signed
distance from $m$'s flag threshold, positive on the unflagged side and scaled so one unit means
the same for every metric, \chg{$\omega_{\mathrm{m}}$} is the weight for metric $m$'s contribution to the objective,
and \chg{$d=0.5$} is the buffer at which the penalty vanishes.

We obtain $J_{\mathrm{GRCR}}$ from a forward pass
through frozen FlashTAP and backpropagate to each position's embedding. The dot product of the objective's gradient \rev{with respect to}
position $i$ with the embedding difference between a candidate amino acid $a$ and the
original, $\mathrm{orig}(i)$, first-order estimates that substitution's effect \citep{ebrahimi2018hotflip}:
\begin{equation}
\Delta(i\!\rightarrow\!a)\approx-\nabla J_{\mathrm{GRCR}}\big|_i\cdot(W_a-W_{\mathrm{orig}(i)}),
\label{eq:intro_posthoc}
\end{equation}
where $W_a$ and $W_{\mathrm{orig}(i)}$ are the embeddings of the candidate and original amino acid,
and the minus sign makes a larger $\Delta$ correspond to a greater predicted reduction in
$J_{\mathrm{GRCR}}$. Top mutations ranked by their predicted effect on $J_{\mathrm{GRCR}}$ are added assuming additivity to create single, double and
triple mutants. These are scored using FlashTAP and the best \chg{candidate} is committed. This
process loops until \rev{the calibrated risk of any flag, $P_{\mathrm{any}}$, falls below 0.1}, no verified proposal improves the
objective, or 50 rounds are reached. \rev{$P_{\mathrm{any}}$} is built on FlashTAP's
pretrained flag-probability calibrator, $P_m(\mathrm{flag}\mid v_m)$,
\begin{equation}
P_{\mathrm{any}}(v)=1-\prod_{m\in\{\mathrm{PSH,PPC,PNC,SFvCSP}\}}\left[1-P_m(\mathrm{flag}\mid
v_m)\right],
\label{eq:intro_pany}
\end{equation}
where $v$ is the sequence's current metric vector and $v_m$ is metric $m$'s value.

\textbf{Stochastic calibrated-risk repair (SCR).} SCR searches for substitutions that drive
$P_{\mathrm{any}}$ \rev{(Equation~\ref{eq:intro_pany})} below \rev{0.05}.

In practice, $\chg{P_{\mathrm{any}}}$ comes from an isotonic calibration, giving a stepwise
function, making it difficult to separate mutations with the same $P_{\mathrm{any}}$. To mitigate
this, we fit a smooth logistic calibrator on the isotonic curve, \chg{giving the smooth estimate
$\hat P_{\mathrm{any}}$} (Appendix~\ref{sec:posthoc_methods}).

Each round draws 600 random single mutations and scores them with FlashTAP. Candidates are built
by greedily adding whichever mutation reduces $\chg{\hat P_{\mathrm{any}}}$ most, assuming each
addition's effect is additive. The candidate achieving the lowest $P_{\mathrm{any}}$ and $\chg{\hat P_{\mathrm{any}}}$, below the
starting sequence's, is chosen.

\paragraph{Fixed-backbone inverse folding.}
We use AntiDIF \citep{branson_antidif_nodate}, an antibody-specific discrete-diffusion model for
fixed-backbone inverse folding. At reverse-diffusion step $t$, its frozen denoising network
produces logits and, from them, a predicted distribution over the \chg{denoised} sequence,
\begin{equation}
\ell_t=f_\theta(x_t,B,t), \qquad \hat p_{0,t}=\operatorname{softmax}(\exp(\ell_t)),
\label{eq:intro_antidif_step}
\end{equation}
where $x_t$ is the current noisy sequence, $B$ is the fixed native backbone, $f_\theta$ is the
learned network, $\ell_t$ is the logit vector produced at step $t$, and $\hat p_{0,t}$ is
AntiDIF's predicted distribution over \chg{the denoised sequence $x_0$}\rev{, in the double-exponential form AntiDIF was trained with (Appendix~\ref{sec:antidif_methods})}. AntiDIF combines $\hat p_{0,t}$ with
$x_t$ \chg{under its forward-noising schedule} to build the reverse posterior,
$\pi_t=q_t(x_{t-1}\mid x_t,\hat p_{0,t})$, whose position-wise mode we take as the next state (argmax sampling).

To steer sampling towards lower developability risk, we build a soft relaxation of the
logits for scoring,
\begin{equation}
z_t=\operatorname{softmax}(\ell_t/T_s),
\label{eq:intro_antidif_soft}
\end{equation}
where $T_s$ is a temperature controlling how sharply peaked this relaxed distribution is.
FlashTAP scores this soft sequence, and its four outputs combine into a developability risk,
\begin{equation}
R_t=\sum_{m\in\{\mathrm{PSH,PPC,PNC,SFvCSP}\}}\frac{1}{\beta}\operatorname{softplus}
\bigl(\beta\,\varepsilon_m(z_t)\bigr),
\label{eq:intro_antidif_risk}
\end{equation}
where $\varepsilon_m(z_t)$ is how far metric $\chg{m}$ passes into the flagged side of its
threshold under the soft sequence and $\beta$ sets the sharpness of the hinge. We take this
risk's gradient with respect to the logits and perturb them in the risk-reducing direction,
\begin{equation}
g_t=\nabla_{\ell_t}R_t, \qquad \ell'_t=\ell_t-\lambda\,\mathcal N(g_t),
\label{eq:intro_antidif_guidance}
\end{equation}
where $g_t$ is the gradient, $\lambda$ is the guidance strength, and $\mathcal N$ \chg{unit-normalises
each position's gradient, then removes its mean component}. We recompute $\hat p_{0,t}$ and the
reverse posterior from $\ell'_t$ and again take the mode. \chg{We run 30 seeds per antibody and
setting with the CDRs fixed \rev{by design, so guidance never edits the paratope}; each trajectory is deterministic given its seed, and the
minimum-FlashTAP-risk output of the 30 is the design we evaluate.}

\paragraph{De novo backbone hallucination.}
We apply guidance in Germinal \citep{mille-fragoso_efficient_2026}, a de novo antibody generation
pipeline. During its AlphaFold-Multimer-mediated \citep{evans_protein_2021} backbone
hallucination, sequence logits are updated by gradient descent on an AlphaFold-derived structural
objective and an AbLang-2 \citep{olsen_addressing_2024} language-model naturalness objective. Naively
combining their gradients
(e.g.\ a weighted sum) risks one objective's update being cancelled whenever it points opposite
another's on the same logit. PCGrad \citep{yu_multi-task_2020} instead removes from each gradient
only the specific component that conflicts with another,
\begin{equation}
g_{\mathrm{AF},t},g_{\mathrm{LM},t}=\operatorname{PCGrad}(g_{\mathrm{AF},t}^{\mathrm{raw}},
g_{\mathrm{LM},t}^{\mathrm{raw}}),
\label{eq:intro_denovo_baseline}
\end{equation}
where $g_{\mathrm{AF},t}^{\mathrm{raw}}$ and $g_{\mathrm{LM},t}^{\mathrm{raw}}$ are the raw
per-objective gradients and $g_{\mathrm{AF},t}$, $g_{\mathrm{LM},t}$ are their deconflicted
components.

We add developability as a third objective on top of this existing pair. \rev{The} FlashTAP gradient is
rescaled to the norm of the already-merged AF+LM gradient, then all three components are
deconflicted again, jointly,
\begin{equation}
g_t=\operatorname{PCGrad}_3\!\left(g_{\mathrm{AF},t},g_{\mathrm{LM},t},
\lambda_t\,\tilde g_{\mathrm{dev},t}\right),
\label{eq:intro_denovo}
\end{equation}
where $\tilde g_{\mathrm{dev},t}$ is the gradient of the same developability risk $R_t$ defined in
Equation~\ref{eq:intro_antidif_risk} \rev{after this rescaling}, and
$\lambda_t$ is a scale ramping up over hallucination so developability shapes the sequence gently
rather than dominating early.

Appendices~\ref{sec:posthoc_methods}, \ref{sec:antidif_methods} and~\ref{sec:supp_denovo} specify
further implementation details, \chg{and Appendix~\ref{sec:supp_methods} the evaluation
criteria and datasets}.

\section{Results}

\subsection{Post-hoc repair reduces developability flags but is limited by CDR locking}
\label{sec:repair}

\rev{We assessed GRCR and SCR with either the full Fv mutable or the CDRs locked. Both were evaluated on a 34-antibody panel spanning diverse native developability risks (Appendix~\ref{tuning_set}). Final evaluations used classical TAP because of reported discrepancies between the surrogate and original TAP metrics \citep{ellmen_modelling_2026}. FlashTAP recovered 90\% of native classical-TAP flags but only 21\% of those left after repair (Appendix~\ref{sec:surrogate_fidelity}). A design is ``clean'' if it has no risk flags, and ``rejected'' if TAP could not score it, which happens when ABodyBuilder2 \citep{abanades_immunebuilder_2023}, TAP's structure model, cannot model the Fv.}

\rev{With the CDRs locked (Table~\ref{tab:steer}), GRCR and SCR cleared 27/71 (38\%) and 26/71 (37\%) native flags and introduced six and seven new ones. With the full Fv mutable, they cleared 54/71 (76\%) and 60/71 (85\%) and introduced five and two, placing 64\% and 52\% of mutations in the CDRs (Appendix~\ref{sec:mutation_burden}). GRCR's first three full-Fv mutations already solved 38 of the 71 flags (Appendix~\ref{sec:cheap_baselines}). The full-Fv gain held on a 60-antibody holdout (Appendix~\ref{sec:repair_holdout}).}

\rev{Cheap baselines left more flags than GRCR. With the CDRs locked, surface neutralisation, random mutation (best of three seeds) and germline reversion left 61, 62 and 56 flags, against 49 for GRCR (Appendix~\ref{sec:cheap_baselines}).}

\rev{Table~\ref{tab:steer} also reports mean structural self-consistency and IgLM sequence naturalness \citep{shuai_iglm_2023}. IgLM log-likelihood fell below native in every setting, most with the CDRs locked. Framework-only SCR drifted further structurally than framework-only GRCR.}

  \begin{table*}[t]
  \caption{\rev{Post-hoc repair on the 34-antibody panel (71 native classical-TAP flags). ``Solved'' counts native flags cleared and ``added'' counts new flags. Final flags cover scoreable designs. Mutations, C$\alpha$ RMSD to the refolded native and IgLM $\Delta$LL to native are per-design means. Negative $\Delta$LL means lower naturalness. * marks $p<0.05$ versus native (paired Wilcoxon, Holm within column).}}
  \label{tab:steer}
  \centering
  \small
  \setlength{\tabcolsep}{4pt}
  \begin{tabular}{llcccccccc}
  \toprule
  & & \multicolumn{5}{c}{\chg{Classical TAP}} &
    \multicolumn{3}{c}{Cost} \\
  \cmidrule(lr){3-7}\cmidrule(lr){8-10}
  Method &
  \shortstack[l]{Mutable\\region} &
  \shortstack{Final\\flags} &
  \chg{Solved} &
  \chg{Added} &
  Clean &
  Rej. &
  \shortstack{Mean\\muts.} &
  \shortstack{\chg{Mean RMSD}\\(\AA)} &
  \shortstack{\chg{Mean IgLM}\\$\Delta$LL} \\
  \midrule
  GRCR & Framework only & 49* & 27 & \chg{6} & 3/34  & 1/34 & 15.8 & \chg{0.92} & \chg{$-0.42$*} \\
     & \chg{Full Fv} & 22* & 54 & \chg{5} & 18/34 & 0/34 & 11.9 & \chg{0.85} & \chg{$-0.28$*} \\
  \addlinespace
  SCR & Framework only & 51* & 26 & \chg{7} & 5/34  & 1/34 & \rev{28.4} & \chg{1.41} & \chg{$-0.73$*} \\
     & \chg{Full Fv} & 13* & 60 & \chg{2} & 21/34 & 0/34 & 23.4 & \chg{1.55} & \chg{$-0.42$*} \\
  \bottomrule
  \end{tabular}
  \end{table*}

\subsection{Fixed-backbone inverse folding with FlashTAP guidance can reduce developability flags with minimal structural drift or loss of naturalness}
\label{sec:diagnosis}
\label{sec:antidif}

\rev{Post-hoc repair optimises developability without regard to structural degradation or loss of naturalness. Inverse folding supplies both, since sequences are conditioned on the native backbone and drawn from a model aware of antibody-likeness. We therefore tested whether FlashTAP steering of AntiDIF \citep{branson_antidif_nodate} (Section~\ref{sec:methods_overview}) would reduce flags at lower cost.}

\rev{Guidance solved twice as many native flags as the unguided control and added the same number, cutting the final burden from 64 to 52 of 71. Structural drift and naturalness differed only slightly, though significantly (Table~\ref{tab:antidif_argmax}). Guidance also cleared more flags on the 60-antibody holdout (Appendix~\ref{sec:repair_holdout}).}

\begin{table*}[t]
\caption{\rev{AntiDIF on the 34-antibody panel with the CDRs locked. Each antibody contributes its lowest-FlashTAP-risk design of 30 argmax seeds (Section~\ref{sec:methods_overview}). Columns as in Table~\ref{tab:steer}. * marks $p<0.05$ versus unguided (paired Wilcoxon).}}
\label{tab:antidif_argmax}
\centering
\small
\setlength{\tabcolsep}{3pt}
\begin{tabular}{lrrrrrrrr}
\toprule
Setting & Native & Solved & Added & Final & Clean & Rej. &
\chg{Mean RMSD} (\AA) & \chg{Mean $\Delta$IgLM} \\
\midrule
Unguided argmax
& 71 & 11 & 4 & 64 & 3/34 & 0/34 & 0.592 & $+0.0077$ \\
Guided argmax, $\lambda=0.5$
& 71 & 23 & 4 & 52* & 4/34 & 0/34 & 0.636* & $-0.0796*$ \\
\bottomrule
\end{tabular}
\end{table*}

\subsection{FlashTAP guidance during de novo design reduces developability flags of initial designs}
\label{sec:denovo_results}

\begin{figure*}[t]
\centering
\includegraphics[width=\linewidth]{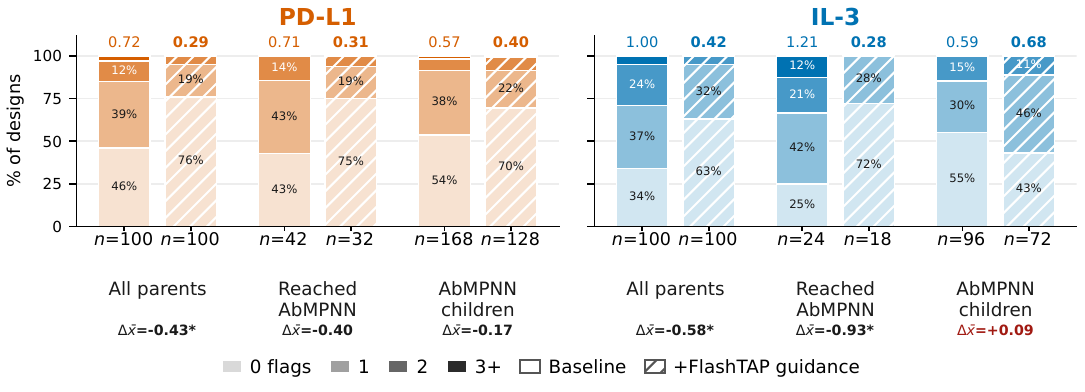}
\caption{\rev{Developability of de novo Germinal designs, shown as classical-TAP flag distributions at three pipeline stages, one panel per target. Means sit above the bars, and $\Delta\bar{x}$ is the guided-minus-baseline difference in means. ``Reached AbMPNN'' parents passed Germinal's initial filters and seed the children. * marks $p<0.05$ versus baseline (permutation test, Holm-corrected over six tests).}}
\label{fig:denovo_tap}
\end{figure*}

\chg{Guidance so far has acted after a backbone was fixed. Shaping the sequence logits while the
backbone is still being constructed lets developability influence the design before risks are inherent to the structure. Thus, we integrated FlashTAP into the Germinal pipeline
\citep{mille-fragoso_efficient_2026} to steer de novo backbone generation.}
\chg{We evaluated 100 trajectories per setting for PD-L1 and IL-3 (400 total), scoring all parents,
the 116 that passed initial filters, and their 464 children, four per parent, \rev{whose CDRs Germinal redesigns with the antibody inverse-folding model AbMPNN \citep{dreyer_abmpnn_2023}}.}

\rev{Judged on design-stage sequences, as Germinal judges its own guidance \citep{mille-fragoso_efficient_2026}, FlashTAP guidance roughly halved mean classical-TAP flags across all 400 hallucinated parents, in the same direction for both targets (Figure~\ref{fig:denovo_tap}; Appendix Table~\ref{tab:germinal_parent_all}). Across both targets, mean flags fell from 0.86 to 0.36 per parent (difference $-0.505$, 95\% CI $[-0.645,-0.365]$). Among parents that reached AbMPNN, the guided-minus-baseline difference in mean flags was $-0.40$ for PD-L1 and $-0.93$ for IL-3. After CDR redesign, neither difference was significant ($-0.17$ and $+0.09$).}

\rev{GRCR, chosen for its lower naturalness cost (Table~\ref{tab:steer}), restored developability lost to AbMPNN without changing mean interface confidence (ipTM), though individual designs gained or lost binding (Appendix~\ref{sec:supp_grcr_children}). A seed-matched PD-L1 run over 210 seeds reproduced this pattern. Guidance cut mean parent flags by 56.5\%, and AbMPNN reduced the gain. GRCR cut guided children from 0.312 to 0.115 mean flags. Accepted designs were 34/34 TAP-clean against 17/23 for baseline. GPU time per clean accepted design halved, from 20.2 to 9.1 hours (Appendices~\ref{sec:pdl1_seeded210} and~\ref{sec:cost}).}

\section{Discussion}
\label{sec:discussion}

\rev{FlashTAP's effectiveness depends on where it is introduced. Post-hoc repair rescues most flags with the whole Fv mutable, but CDR-locking forces framework editing that costs naturalness and self-consistency. Steering inverse-folding sampling approaches the CDR-locked reduction with far less drift in self-consistency and naturalness, though unevenly across antibodies, consistent with some developability risks being fixed by the backbone itself.}

\rev{Guided hallucination alone left no measurable gain after CDR redesign. Guidance with repair was strongest, leaving every accepted PD-L1 design TAP-clean at half the GPU time per clean design.}

\rev{FlashTAP misses most flags left after repair, so final designs need classical TAP. Repair edits, over half in the CDRs with the full Fv mutable, can alter affinity or specificity, which we did not measure. A more decisive de novo comparison would need about 1,000 designs per setting, across more targets.}

\bibliographystyle{plainnat}
\bibliography{refs_clean}

\newpage
\appendix
\section{Shared evaluation setup}
\label{sec:supp_methods}

\subsection{Primary 34-antibody evaluation cohort}
\label{tuning_set}
The dataset comprises 34 paired Fv sequences selected from curated SAbDab
\citep{schneider_sabdab_2022} to provide diversity in native classical-TAP risk profiles.
Antibody regions were assigned using ANARCI \citep{dunbar_anarci_2016} and IMGT numbering
\citep{lefranc_imgt_2003}; IMGT CDRs are residues 27--38, 56--65 and 105--117. All 34 native
sequences were successfully numbered, modelled and scored by classical TAP, so the complete
classical-TAP metric profile is available for every Fv. The distribution of total native TAP flags
is 0 flags for 1 Fv, 1 flag for 8, 2 flags for 14, 3 flags for 9, and 4 flags for 2. In total,
the set contains 71 metric-level flags: PSH 16 (14 amber, 2 red), PPC 20 (20 amber), PNC 21
(20 amber, 1 red), and SFvCSP 14 (12 amber, 2 red).

\FloatBarrier
\subsection{Independent 60-antibody holdout}
\label{sec:repair_holdout}
\rev{We developed the repair methods on the 34-antibody cohort, so it cannot measure generalisation. We therefore held out a second, disjoint panel of 60 antibodies, filtered for leakage and excluded from all method development. Its native sequences carry 103 classical-TAP flags. Table~\ref{tab:repair_holdout} reports flag resolution, clean designs and failures, with all 60 antibodies as the denominator.}

\rev{Across the two optimisers, framework-only repair cleared 57\% of native flags and gave 36.7\% clean designs, with 2.5\% rejected. Full-Fv repair cleared 91.7\% and gave 81.7\% clean designs, with none rejected.}

\rev{We chose AntiDIF's guidance strength on the 34-antibody cohort, so Table~\ref{tab:antidif_argmax} is not a held-out estimate. On the holdout, with the same strength ($\lambda=0.5$), 30 argmax seeds and minimum-FlashTAP-risk selection, guidance solved 43 native flags against 27 without it and added five against three. It left 65 flags against 79 and doubled the clean designs from 8/60 to 16/60, with none rejected. It left fewer flags than the unguided setting for 21 antibodies and more for 7 ($p=0.017$, paired Wilcoxon on flags per antibody).}
\begin{table}[!ht]
\caption{Classical-TAP outcomes on the independent 60-antibody flagged panel, whose native
sequences carry 103 flags. ``Flags solved'' counts native flagged metrics that became unflagged.
Unscorable designs solve no flags and remain in the clean-rate and rejection denominators.}
\label{tab:repair_holdout}
\centering
\small
\setlength{\tabcolsep}{4pt}
\begin{tabular}{llrrr}
\toprule
Method & Mutable region & Flags solved & Clean & Rej. \\
\midrule
GRCR & Framework only & 60/103 & 20/60 & 0/60 \\
     & Full Fv        & 92/103 & 48/60 & 0/60 \\
SCR  & Framework only & 57/103 & 24/60 & 3/60 \\
     & Full Fv        & 97/103 & 50/60 & 0/60 \\
\addlinespace
\revcolor AntiDIF & \revcolor Framework only & \revcolor 27/103 & \revcolor 8/60 & \revcolor 0/60 \\
\revcolor AntiDIF + guidance & \revcolor Framework only & \revcolor 43/103 & \revcolor 16/60 & \revcolor 0/60 \\
\bottomrule
\end{tabular}
\end{table}

\FloatBarrier

\subsection{Structural self-consistency}
\rev{Designed and native sequences were refolded with FlashABB and compared by C$\alpha$ RMSD after
Kabsch alignment. RMSD to the FlashABB-refolded native is the self-consistency measure in
Tables~\ref{tab:steer} and~\ref{tab:antidif_argmax}.}

\subsection{Sequence naturalness}
\rev{We scored sequence naturalness with IgLM \citep{shuai_iglm_2023}, conditioning each chain on its
chain type and on human as the species, and report the change in mean per-residue log-likelihood,
averaged over the two chains, relative to the paired native sequence. Negative values mean lower
naturalness, that is, a sequence further from the human antibody repertoire as IgLM models it.}

\subsection{FlashTAP outputs}
We use FlashTAP, the frozen developability head described in
\citet{ellmen_modelling_2026}. It predicts four TAP metrics directly from a paired
VH$|$VL sequence: PSH, PPC, PNC and SFvCSP. The fifth TAP metric, total CDR length, is
\chg{not predicted by FlashTAP. It is invariant within the fixed-length post-hoc and inverse-folding
experiments.}

\subsection{\chg{Classical-TAP evaluation thresholds}}
\chg{For both FlashTAP and classical-TAP values,} a metric is counted as flagged at the canonical current classical-TAP
unflagged/amber boundary: PSH $\leq110.88$ or $\geq168.61$, PPC $\geq1.34$, PNC $\geq2.02$, or
SFvCSP $\leq-6.04$. Amber and red violations are both counted as flags.

\subsection{\chg{Calibrated flag probabilities}}
\chg{FlashTAP ships a per-metric calibrator mapping a predicted value to a flag
probability $P_m(\mathrm{flag}\mid v_m)$, from which we form the joint risk
$P_{\mathrm{any}}$ of Equation~\ref{eq:intro_pany}. Two crossings of this scale recur
below: $P(\mathrm{flag})=0.5$ marks a single metric's flag boundary and anchors GRCR's
margins, while $P_{\mathrm{any}}=0.05$ is the joint-risk target \rev{of AntiDIF and Germinal
guidance and SCR's stopping criterion. GRCR stops at $P_{\mathrm{any}}<0.1$.}}

\FloatBarrier
\subsection{FlashTAP--classical-TAP discrepancies}
\label{sec:surrogate_fidelity}
We assessed surrogate fidelity on the designs from the two post-hoc methods reported in the main
text: GRCR and SCR, each with framework-only and full-Fv mutability. Classical TAP scored 134 of
the 136 outputs, giving 536 paired metric comparisons. Spearman's $\rho$ was 0.52 for PSH, 0.72
for PPC, 0.81 for PNC and 0.69 for SFvCSP, consistent with the metric-dependent concordance in
the original FlashTAP validation \citep[Supplementary Fig.~F2]{ellmen_modelling_2026}.
\chg{Table~\ref{tab:posthoc_flashtap} gives the surrogate's own view of the same four settings,
which is uniformly more optimistic than the classical-TAP outcome in Table~\ref{tab:steer}.}

\begin{table}[t]
\caption{\chg{FlashTAP optimisation outcomes for the four post-hoc settings reported in
Table~\ref{tab:steer}. These surrogate outcomes are shown as optimisation diagnostics; all final
claims use classical TAP.}}
\label{tab:posthoc_flashtap}
\centering
\small
\begin{tabular}{llrr}
\toprule
Method & Mutable region & Final flags & Clean \\
\midrule
GRCR & Framework only & 18 & 22/34 \\
     & \chg{Full Fv}  &  2 & 33/34 \\
SCR  & Framework only &  8 & 27/34 \\
     & \chg{Full Fv}  &  0 & 34/34 \\
\bottomrule
\end{tabular}
\end{table}

\begin{table}[t]
\caption{Binary flag agreement between FlashTAP and classical TAP on the 134 scoreable GRCR and
SCR designs. ``Flagged'' combines amber and red calls under the shared canonical thresholds.}
\label{tab:surrogate_confusion}
\centering
\small
\begin{tabular}{lrr}
\toprule
& Classical unflagged & Classical flagged \\
\midrule
FlashTAP unflagged   & 398 & 107 \\
FlashTAP flagged &   3 &  28 \\
\bottomrule
\end{tabular}
\end{table}

\chg{Table~\ref{tab:surrogate_confusion} gives the binary flag agreement.} The scorers agreed on 426/536 comparisons (79\%), but 398 agreements were jointly unflagged.
FlashTAP recovered 28/135 (21\%) classical-TAP flags, missing 107 while making three
FlashTAP-only flag calls. Of the 110 disagreements, \rev{only} 30 (27\%) lay within 10\% of a
decision boundary. Agreement \rev{therefore comes mostly from the jointly unflagged class, and
most disagreements are not explained by closeness to a threshold. We consequently retain
classical TAP for final evaluation.}

\begingroup\revcolor
\paragraph{Agreement before and after repair.} Table~\ref{tab:surrogate_before_after} applies the same comparison to the 34 native sequences. FlashTAP recovered 64 of the 71 native classical-TAP flags (90\%), against 21\% after repair. Rank correlation fell less than recall. Spearman's $\rho$ moved from 0.60 to 0.52 for PSH, 0.86 to 0.72 for PPC and 0.91 to 0.69 for SFvCSP. It rose from 0.64 to 0.81 for PNC.

The mean absolute error between FlashTAP and classical TAP, in the margin units of Appendix~\ref{sec:posthoc_methods}, changed little for PSH (0.61 before repair, 0.63 after) and PPC (0.09 and 0.09). It rose modestly for PNC (0.15 to 0.17) and SFvCSP (0.16 to 0.21). FlashTAP is therefore barely less accurate on repaired designs. Recall falls because repair stops each metric just inside FlashTAP's boundary, where an error of a fraction of a margin unit is enough to flip the classical-TAP call.

\begin{table}[t]
\revcolor\revcaption
\caption{Agreement between FlashTAP and classical-TAP flag calls (four per sequence) on the 34
native sequences and on the scoreable repaired designs, under the same thresholds for both scorers.
``Recall'' is the share of classical-TAP flags that FlashTAP also flags.}
\label{tab:surrogate_before_after}
\centering
\small
\setlength{\tabcolsep}{4pt}
\begin{tabular}{llrrrr}
\toprule
Sequences & Mutable region & Calls & Agreeing & Recall & FlashTAP only \\
\midrule
Native            &                & 136 & 112 (82\%) & 64/71 (90\%)  & 17 \\
\addlinespace
All repaired      &                & 536 & 426 (79\%) & 28/135 (21\%) & 3 \\
\quad GRCR        & Framework only & 132 &  95 (72\%) & 15/49 (31\%)  & 3 \\
                  & Full Fv        & 136 & 116 (85\%) &  2/22 (9\%)   & 0 \\
\quad SCR         & Framework only & 132 &  92 (70\%) & 11/51 (22\%)  & 0 \\
                  & Full Fv        & 136 & 123 (90\%) &  0/13 (0\%)   & 0 \\
\bottomrule
\end{tabular}
\end{table}

\endgroup

\FloatBarrier
\section{Post-hoc repair}
\label{sec:supp_posthoc}

\subsection{Hyperparameters and algorithmic details}
\label{sec:posthoc_methods}

\rev{Below, $v=(v_{\rm PSH},v_{\rm PPC},v_{\rm PNC},v_{\rm SFvCSP})$ denotes the four outputs of frozen FlashTAP \citep{ellmen_modelling_2026}; PPC and PNC are favourable when lower, SFvCSP when higher, and PSH when it lies within its lower and upper safe boundaries. GRCR's ranking in Equation~\ref{eq:intro_posthoc} follows HotFlip and related differentiable sequence optimisation methods \citep{ebrahimi2018hotflip,linder2021fastseqprop}. In CDR-locked runs, IMGT positions 27--38, 56--65 and 105--117 are excluded from every candidate pool; full-Fv runs leave all positions available.}

\paragraph{Gradient-ranked combinatorial repair (GRCR).}
To stop rewarding a metric once it is safely inside its unflagged region, GRCR uses normalised
\chg{margins} $\mu_m$ from the FlashTAP calibrator's $P(\mathrm{flag})=0.5$ crossings $c_m$. For PSH,
$c_{\rm PSH}^{-}$ and $c_{\rm PSH}^{+}$ are the lower and upper safe crossings; the other metrics
have one relevant crossing. \chg{The denominators are fixed per-metric scale constants taken from
the classical-TAP thresholds; they set only the relative scale of the four margins and never move
a flag boundary.} All margins are dimensionless:
\begin{align}
\mu_{\mathrm{PSH}}(v)&=\frac{\min(v_{\mathrm{PSH}}-c_{\mathrm{PSH}}^{-},
                                      c_{\mathrm{PSH}}^{+}-v_{\mathrm{PSH}})}{29.0},\\
\mu_{\mathrm{PPC}}(v)&=\frac{c_{\mathrm{PPC}}-v_{\mathrm{PPC}}}{4.22},\qquad
\mu_{\mathrm{PNC}}(v)=\frac{c_{\mathrm{PNC}}-v_{\mathrm{PNC}}}{4.42},\\
\mu_{\mathrm{SFvCSP}}(v)&=\frac{v_{\mathrm{SFvCSP}}-c_{\mathrm{SFvCSP}}}{30.6}.
\end{align}
\chg{Positive margins are unflagged.} With $[z]_+=\max(0,z)$, the objective is
\begin{equation}
J_{\mathrm{GRCR}}(v)=4[d-\mu_{\mathrm{PSH}}(v)]_+^2+
       \sum_{m\in\{\mathrm{PPC},\mathrm{PNC},\mathrm{SFvCSP}\}}
       [d-\mu_m(v)]_+^2,\qquad d=0.5.
\label{eq:GRCR_objective}
\end{equation}
The first term gives PSH four times the weight of each other metric. A metric contributes only
while its margin is below the buffer $d$; the loss is flat beyond \chg{that buffer} rather than
continually favouring more extreme metric values. At each round, GRCR scores with FlashTAP the top 200 ranked substitutions together with the 12
highest-ranked distinct-position pairs and 8 triples. It commits the smallest mutation set within
$\delta=0.3$ objective units of the best measured proposal and prevents repeated editing of a
position. Its single trajectory stops at $P_{\mathrm{any}}<0.1$, when no verified proposal
improves the objective, or after 50 rounds.

\paragraph{Stochastic calibrated-risk repair (SCR).}
SCR instead optimises calibrated flag risk. Because the isotonic calibrators are not
differentiable, five monotone logistic branches are fitted (low/high PSH and one branch for each
other metric). For branch $b$, $q_b$ selects the metric, $a_b$ is the fitted slope,
$s_b\in\{-1,+1\}$ encodes the flagged direction, and \rev{$t_b$ is the calibrator's half-probability crossing, unless a fixed target (PSH 110.11--168.06, PPC and PNC 0.75, SFvCSP $-7.5$) is stricter; then $t_b$ is that target shifted 0.10 margin widths toward safety. This gives $t_b=111.6$ and $165.2$ for PSH, $0.33$ for PPC, $0.31$ for PNC and $-6.50$ for SFvCSP.} With $\operatorname{softplus}(z)=\log(1+e^z)$, \chg{the smooth logistic estimate of
$P_{\mathrm{any}}$ used during search} is
\begin{equation}
\hat P_{\mathrm{any}}(v)=1-\exp\left[-\sum_b w_b\,\operatorname{softplus}
       \left(s_ba_b(v_{q_b}-t_b)\right)\right],
\label{eq:SCR_objective}
\end{equation}
where $w_b=0.5$ for each PSH branch and 1 otherwise. \rev{Selection and stopping use the isotonic $P_{\mathrm{any}}$ of Equation~\ref{eq:intro_pany}, the probability that at least one of the four metrics is flagged under a product approximation, not the logistic fits.} A candidate is accepted only after its hard sequence has been rescored, so the
logistic objective guides the batch search but does not replace the original calibrated risk.
Each round scores with FlashTAP 600 admissible singles sampled without replacement, uses their measured metric changes to propose batches
of 3, 6 and 12 mutations, and retains the best single as a fallback. Across four restarts and at
most 32 rounds, SCR selects the verified proposal with lowest $P_{\mathrm{any}}$; when none lowers
that quantity, it uses the largest verified decrease in $\hat P_{\mathrm{any}}$ per mutation. Search stops at
$P_{\mathrm{any}}<0.05$ or the budget, followed by greedy backward deletion. Unlike GRCR's bounded
margin, $\hat P_{\mathrm{any}}$ keeps decreasing inside the discrete unflagged region\rev{, so SCR can keep adding safety
margin.}

The unequal trajectories, restart counts, round limits and stopping thresholds mean that GRCR and
SCR compare two practical repair strategies; they are not a compute-matched algorithmic ablation.

\begingroup\revcolor
\subsection{Mutation burden}
\label{sec:mutation_burden}
\rev{Table~\ref{tab:mutation_burden} splits the mutations of Table~\ref{tab:steer} by chain and by IMGT region. Full-Fv repair places 64\% of GRCR's and 52\% of SCR's mutations in the CDRs. It changes 12.7\% and 20.6\% of CDR positions on average, and only two GRCR designs leave every CDR residue unchanged. Full-Fv repair also needs fewer mutations than CDR-locked repair, because CDR edits move the TAP metrics further. The CDRs make up 24\% of the Fv but receive 52 to 64\% of full-Fv mutations. The larger flag reduction of full-Fv repair is therefore an upper bound on what repair can remove while keeping the paratope.}

\rev{Framework-only runs locked the IMGT CDRs under the ANARCI release used at run time. Renumbering with the current release places 5 of their 1,504 substitutions, in 6NF2 and 8DVD, at CDR boundary positions. Capping the number of mutations lowers the burden at little cost in flags (Appendix~\ref{sec:cheap_baselines}). A stricter mutable set would lower it further, and SCR already ends with a deletion pass.}\endgroup

\begin{table}[t]
\revcolor\revcaption
\caption{Mutations per design on the 34-antibody panel. Percentages are the share of each chain,
and of the whole Fv, that repair changed; CDRs are IMGT CDR1 to 3.}
\label{tab:mutation_burden}
\centering
\small
\setlength{\tabcolsep}{4pt}
\begin{tabular}{llrrrrrr}
\toprule
& & & \multicolumn{3}{c}{Sequence mutated (\%)} & \multicolumn{2}{c}{In CDRs} \\
\cmidrule(lr){4-6}\cmidrule(lr){7-8}
Method & Mutable region & Mean muts. & Heavy & Light & Fv & Mean & Share \\
\midrule
GRCR & Framework only & 15.8 & 5.9  & 7.7  & 6.7  & 0.1  & 0\% \\
     & Full Fv        & 11.9 & 5.4  & 4.4  & 5.0  & 7.6  & 64\% \\
\addlinespace
SCR  & Framework only & 28.4 & 10.9 & 13.5 & 12.1 & 0.1  & 0\% \\
     & Full Fv        & 23.4 & 10.0 & 9.5  & 9.8  & 12.2 & 52\% \\
\bottomrule
\end{tabular}
\end{table}

\begingroup\revcolor
\subsection{Computational cost}
\label{sec:cost}
Table~\ref{tab:cost} gives post-hoc repair time per antibody on one Ada RTX 6000 GPU, excluding
model loading. GRCR took a median of 3 to 7\,s per antibody and SCR 14 to 47\,s.
\endgroup 

\begingroup\revcolor
\paragraph{De novo design at a fixed budget.} Adding the FlashTAP loss did not change the cost of hallucination. On the one host that ran both settings for PD-L1, with A100 80\,GB GPUs, trajectories that completed hallucination took a median of 19.9\,min without guidance ($n=20$) and 20.1\,min with it ($n=38$). That is 11.4 and 11.5\,s per design step (Mann--Whitney $p=0.16$). Hardware matters far more than the loss. The same stage ran about four times slower per step on a Quadro RTX 6000 host, so we compare settings only within a host.

The seed-matched PD-L1 campaign of Appendix~\ref{sec:pdl1_seeded210} was compute-matched by design. Both settings ran on one node with three Quadro RTX 6000 GPUs each for the same 168\,h. In that time the baseline completed 308 trajectories, and guidance with GRCR completed 341. Table~\ref{tab:fixed_budget} pairs this throughput with the TAP-clean acceptance rates of the shared 210-seed cohort. Guidance alone, before AbMPNN and repair, doubled the TAP-clean parents that passed Germinal's initial filters at the same hallucination cost. Guidance with repair produced a TAP-clean accepted design for about half the GPU time of the baseline.

The gain lies in developability, not in the number of designs that pass Germinal's filters. Accepted designs per trajectory did not differ. The counts were 29 of 308 against 37 of 341 over the campaign (Fisher $p=0.60$), and 23 against 34 in the shared cohort ($p=0.15$). Guidance lost more trajectories at the hallucination gate, 44.6\% against 34.4\% ($p=0.010$). What differs is how many accepted designs are also TAP-clean.

Repair, not guidance, accounts for most of that difference at the child stage. GRCR made baseline children as clean as guided children (Table~\ref{tab:four_arm}). Repair is cheap by comparison. GRCR repairs a sequence in seconds on an Ada RTX 6000 GPU (Table~\ref{tab:cost}), whereas replacing a rejected design means running another trajectory of about 1.5 GPU-hours.\endgroup

\begin{table}[t]
\revcolor\revcaption
\caption{Compute per TAP-clean accepted design in the seed-matched PD-L1 campaign. Each setting ran
on three GPUs of one node for 168\,h. Yields come from the shared 210-seed cohort
(Table~\ref{tab:pdl1_seeded210_accepted}). Fisher's exact test on the yields gives $p=6.7\times10^{-5}$
for TAP-clean parents and $p=0.016$ for TAP-clean accepted designs. The guided arm applied GRCR
after AbMPNN.}
\label{tab:fixed_budget}
\centering
\footnotesize
\setlength{\tabcolsep}{4pt}
\begin{tabular}{lrr}
\toprule
& Baseline & +Guidance \\
\midrule
\multicolumn{3}{l}{\emph{Throughput}} \\
\quad Trajectories completed in 504 GPU-hours & 308 & 341 \\
\quad GPU-hours per trajectory & 1.64 & 1.48 \\
\addlinespace
\multicolumn{3}{l}{\emph{Yield per 210 trajectories}} \\
\quad TAP-clean parents passing initial filters\textsuperscript{a} & 38 & 75 \\
\quad TAP-clean accepted designs & 17 & 34 \\
\addlinespace
\multicolumn{3}{l}{\emph{Cost per TAP-clean accepted design}} \\
\quad Trajectories & 12.4 & 6.2 \\
\quad GPU-hours & 20.2 & 9.1 \\
\bottomrule
\end{tabular}

\vspace{2pt}
{\footnotesize \textsuperscript{a}Before AbMPNN and GRCR, so this row isolates guidance.}
\end{table}

\begin{table}[t]
\revcolor\revcaption
\caption{Post-hoc repair time per antibody on the 34-antibody panel, on one Ada RTX 6000 GPU,
excluding model loading. GRCR times come from GPU reruns with the stricter $P_{\mathrm{any}}<0.05$
stop; the runs of Table~\ref{tab:steer} stop at $P_{\mathrm{any}}<0.1$ and take no longer. GRCR
candidate counts are upper bounds (220 per round). SCR runs four restarts, so the two methods are
not compute-matched.}
\label{tab:cost}
\centering
\small
\begin{tabular}{llrrrr}
\toprule
& & \multicolumn{3}{c}{Time per antibody (s)} & \\
\cmidrule(lr){3-5}
Method & Mutable region & Median & Mean & Max & Candidates scored \\
\midrule
GRCR & Framework only & 3.3  & 3.5  & 7.8   & 3{,}301 \\
     & Full Fv        & 6.9  & 6.5  & 18.3  & 1{,}981 \\
\addlinespace
SCR  & Framework only & 47.4 & 52.1 & 137.3 & 26{,}278 \\
     & Full Fv        & 13.9 & 23.8 & 108.0 & 8{,}158 \\
\bottomrule
\end{tabular}
\end{table}

\FloatBarrier

\FloatBarrier

\subsection{Cheap baselines and mutation budget}
\label{sec:cheap_baselines}
\begingroup\revcolor
We compared repair with three cheap baselines on the same 34 antibodies. Each was scored with classical TAP and IgLM (Table~\ref{tab:cheap_baselines}). Germline reversion replaces every framework residue that differs from the closest V (FR1 to FR3) or J (FR4) germline assigned by ANARCI. ANARCI chooses among all species, so mouse antibodies revert to mouse germlines; this is germline reversion, not humanisation. Random mutation makes random non-cysteine substitutions, with three seeds.

Surface neutralisation takes the metrics that classical TAP flags on the native, one at a time. For each, it mutates the most exposed residue driving the flag: K or R to Q for PPC, D to N or E to Q for PNC, I, L, V, M, F, W or Y to S for high PSH, and the charged residues of the chain with the smaller net charge for SFvCSP. Exposure is relative SASA on the ABodyBuilder2 model of the native, the structure classical TAP builds, and only residues above 0.25 are used. Surface neutralisation and random mutation are capped at GRCR's mutation count for the same antibody and region. Surface neutralisation sometimes runs out of exposed candidates first.

GRCR left fewer flags than every heuristic in its region. Surface neutralisation left 61 flags with the CDRs locked and 39 with the full Fv mutable, against 49 and 22 for GRCR ($p=0.032$ and $0.017$, paired Wilcoxon on flags per antibody). Random mutation left 62 to 69 with the CDRs locked and 53 to 70 with the full Fv mutable ($p\le0.012$). Germline reversion was the strongest heuristic. It left 56 flags and solved 18, against GRCR's 27. It gave six clean designs against three for GRCR and raised IgLM naturalness ($\Delta$LL $+0.33$), at a cost of 22.6 mutations. Its difference from GRCR in flags per antibody was not significant ($p=0.14$).

Table~\ref{tab:mutation_budget} truncates each published GRCR trajectory to its first $k$ mutations, in the order GRCR committed them. It then scores the result with classical TAP. With the full Fv mutable, the first three mutations solve 38 of the 71 native flags, and the first ten solve 50. The complete designs solve 54 (11.9 mutations on average).

With the CDRs locked, repair solves 24 flags within five mutations and 27 within ten, as many as the complete designs (15.8 mutations). It leaves fewer flags at ten mutations (46) than at completion (49), because later mutations add flags. Most of the classical-TAP gain therefore comes from the first few mutations. A cap of ten would remove much of the mutation burden at little cost in flags.\endgroup

\begin{table*}[!ht]
\revcolor\revcaption
\caption{Cheap baselines against post-hoc repair on the 34-antibody panel, whose native sequences
carry 71 classical-TAP flags. GRCR and SCR rows repeat Table~\ref{tab:steer}. Surface neutralisation
and random mutation are capped at GRCR's mutation count for each antibody. Random rows give the
range over three seeds; their IgLM $\Delta$LL is the mean over seeds.}
\label{tab:cheap_baselines}
\centering
\small
\setlength{\tabcolsep}{4pt}
\begin{tabular}{llccccccc}
\toprule
& & \multicolumn{5}{c}{Classical TAP} & \multicolumn{2}{c}{Cost} \\
\cmidrule(lr){3-7}\cmidrule(lr){8-9}
Method & \shortstack[l]{Mutable\\region} & \shortstack{Final\\flags} & Solved & Added & Clean & Rej. &
\shortstack{Mean\\muts.} & \shortstack{Mean IgLM\\$\Delta$LL} \\
\midrule
Native (reference) & & 71 & & & 1/34 & 0/34 & 0 & 0 \\
\addlinespace
GRCR & Framework only & 49 & 27 & 6 & 3/34 & 1/34 & 15.8 & $-0.42$ \\
SCR & Framework only & 51 & 26 & 7 & 5/34 & 1/34 & 28.4 & $-0.73$ \\
Germline reversion & Framework only & 56 & 18 & 3 & 6/34 & 0/34 & 22.6 & $+0.33$ \\
Surface neutralisation & Framework only & 61 & 13 & 3 & 3/34 & 0/34 & 10.9 & $-0.21$ \\
Random mutation & Framework only & 62--69 & 4--17 & 4--9 & 1--2/34 & 1--2/34 & 15.8 & $-0.45$ \\
\addlinespace
GRCR & Full Fv & 22 & 54 & 5 & 18/34 & 0/34 & 11.9 & $-0.28$ \\
SCR & Full Fv & 13 & 60 & 2 & 21/34 & 0/34 & 23.4 & $-0.42$ \\
Surface neutralisation & Full Fv & 39 & 33 & 1 & 8/34 & 0/34 & 10.6 & $-0.15$ \\
Random mutation & Full Fv & 53--70 & 10--13 & 5--9 & 1--3/34 & 0--7/34 & 11.9 & $-0.30$ \\
\bottomrule
\end{tabular}
\end{table*}

\begin{table}[!ht]
\revcolor\revcaption
\caption{Classical-TAP outcomes of GRCR designs truncated to their first $k$ mutations, out of 71
native flags. A design with $k$ or fewer mutations counts as its complete design. Complete designs
repeat Table~\ref{tab:steer} and carry 15.8 (framework only) and 11.9 (full Fv) mutations on average.}
\label{tab:mutation_budget}
\centering
\small
\setlength{\tabcolsep}{4pt}
\begin{tabular}{lrrrrrrrr}
\toprule
& \multicolumn{4}{c}{Framework only} & \multicolumn{4}{c}{Full Fv} \\
\cmidrule(lr){2-5}\cmidrule(lr){6-9}
Mutations kept & Final & Solved & Added & Clean & Final & Solved & Added & Clean \\
\midrule
0 (native) & 71 & 0 & 0 & 1 & 71 & 0 & 0 & 1 \\
1 & 61 & 12 & 2 & 3 & 57 & 17 & 3 & 4 \\
2 & 58 & 14 & 1 & 3 & 49 & 26 & 4 & 9 \\
3 & 59 & 17 & 5 & 3 & 38 & 38 & 5 & 12 \\
5 & 49 & 24 & 2 & 3 & 34 & 43 & 6 & 13 \\
10 & 46 & 27 & 2 & 5 & 29 & 50 & 8 & 16 \\
All (complete) & 49 & 27 & 6 & 3 & 22 & 54 & 5 & 18 \\
\bottomrule
\end{tabular}
\end{table}

\FloatBarrier

\section{Fixed-backbone inverse folding}
\label{sec:supp_inverse_folding}

\subsection{Best-of-30 inverse-folding baseline}

For each of the 34 antibodies, FAMPNN \citep{widatalla_fampnn_2025}, ESM-IF1
\citep{hsu_learning_2022}, AntiFold \citep{hoie_antifold_2025} \rev{and} ProteinMPNN
\citep{dauparas_proteinmpnn_2022} each \chg{provided two sequence selections for
comparison}. The first is a
\rev{near-argmax decode at temperature 0.001 (exact argmax for full-sequence FAMPNN).} The second comes from sampling 30 sequences from the model and keeping whichever
FlashTAP scores as lowest risk, which we call best-of-30. \chg{Both selections} were then evaluated with
classical TAP, and designs it could not score were retained as rejected.

\begin{figure*}[t]
\centering
\includegraphics[width=\textwidth]{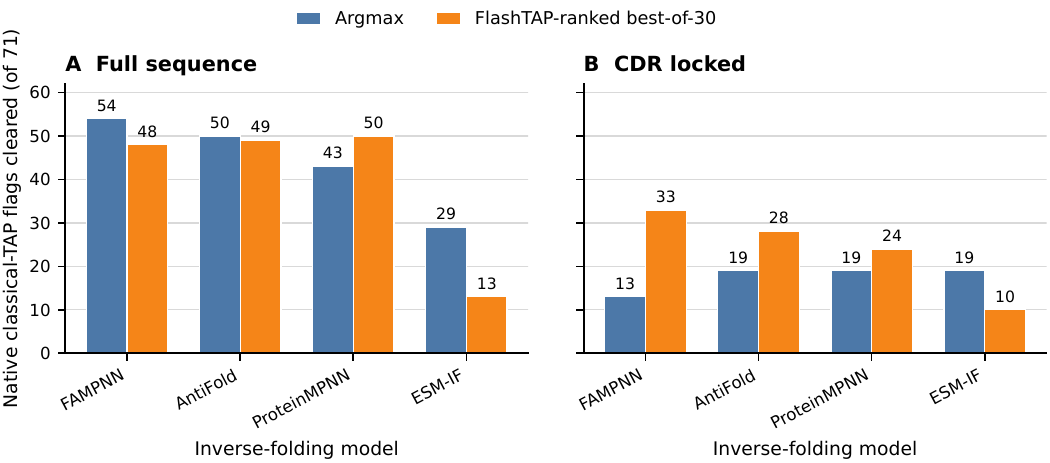}
\caption{Classical-TAP flag resolution for argmax and FlashTAP-ranked
best-of-30 proposals in the full-sequence (A) and CDR-locked (B) settings. Bars show the
total number of native metric flags cleared across the fixed 34-antibody cohort, which
contains 71 native classical-TAP flags; labels above the bars give exact counts. Designs
that classical TAP could not score are retained as rejections and contribute no cleared
flags.}
\label{fig:t0_baseline}
\end{figure*}

\chg{Figure~\ref{fig:t0_baseline} shows that the benefit of FlashTAP-ranked sampling is
model-dependent and is most pronounced when the CDRs are locked. \rev{There,} FAMPNN and AntiFold gain the most
over their \rev{argmax} selections, whereas ESM-IF deteriorates. The naturalness effect is also
model-dependent: best-of-30 selection substantially reduces mean IgLM log-likelihood for FAMPNN
and more modestly for AntiFold and ESM-IF, while ProteinMPNN is essentially unchanged. FlashTAP-ranked sampling therefore does not impose a universal naturalness
penalty, although its largest developability improvement here coincides with a considerable IgLM
cost (Appendix Table~\ref{tab:tier0_naturalness}).}

All 30
draws per model and antibody were scored by FlashTAP before selection; classical TAP was then run
on exactly one selected proposal per model and antibody. Classical-TAP failures are
retained in the denominator rather than treated as cleared flags.

\begin{table*}[t]
\caption{IgLM naturalness cost of the T0 baseline, mean over the 34-antibody cohort.
$\Delta$LL$_{\mathrm{native}}$ is each candidate's mean per-residue log-likelihood minus the
native sequence's own IgLM log-likelihood (0 = indistinguishable from native; more negative is
less natural).}
\label{tab:tier0_naturalness}
\centering
\footnotesize
\setlength{\tabcolsep}{4pt}
\begin{tabular}{lcc@{\hspace{1.1em}}cc}
\toprule
& \multicolumn{2}{c}{Full sequence} & \multicolumn{2}{c}{CDR locked} \\
\cmidrule(lr){2-3}\cmidrule(lr){4-5}
& Argmax & Best-of-30 & Argmax & Best-of-30 \\
Model & $\Delta$LL$_{\mathrm{native}}$ & $\Delta$LL$_{\mathrm{native}}$ & $\Delta$LL$_{\mathrm{native}}$ & $\Delta$LL$_{\mathrm{native}}$ \\
\midrule
FAMPNN      & $-0.03$ & $-0.71$ & $-0.04$ & $-1.41$ \\
AntiFold    & $-0.14$ & $-0.52$ & $-0.27$ & $-0.53$ \\
ProteinMPNN & $-1.14$ & $-1.15$ & $-1.02$ & $-1.02$ \\
ESM-IF      & $-1.38$ & $-1.75$ & $-1.25$ & $-1.58$ \\
\bottomrule
\end{tabular}
\end{table*}

\subsection{AntiDIF guidance method}
\label{sec:antidif_methods}
We use the published AntiDIF checkpoint in evaluation mode and its native reverse-diffusion
schedule $t=150,149,\ldots,1$. We do not skip steps: its categorical posterior is parameterised
for transitions from $t$ to $t-1$. Let $x_0\in\{0,1\}^{L\times20}$ be the native Fv sequence,
with framework positions $\mathcal{F}$ and IMGT CDR positions $\mathcal{C}$, and let $B$ be the
fixed native Fv backbone. At every step we replace the CDR portion of the diffusion state with a
fresh forward-noised draw, $x_{t,\mathcal{C}}\sim q(x_{t,\mathcal{C}}\mid x_{0,\mathcal{C}})$.
Thus, the CDRs are conditioned on their native sequence while remaining at the same noise level
as the framework; hard-clamping \chg{native} CDR identities at intermediate timesteps is off-distribution.

AntiDIF returns logits $\ell_t=f_\theta(x_t,B,t)$, which we guide only at framework positions.
It recovers a predicted \chg{denoised-sequence} distribution as $\hat p_{0,t}=\operatorname{softmax}
(\exp(\ell_t))$\rev{, the double-exponentiated form its checkpoint was trained under rather than a
plain softmax of $\ell_t$,} and builds its reverse posterior $q_t(x_{t-1}\mid x_t,\hat p_{0,t})$ in the
standard D3PM form. \chg{The implementation uses the uniform transition kernel, for which the
posterior reduces to an elementwise product of two length-$K$ vectors per position ($K=20$),}
\begin{equation}
q_t(x_{t-1}\mid x_t,\hat p_{0,t})\;\propto\;
\Bigl[\bar\alpha_{t-1}\,\hat p_{0,t}+\tfrac{1-\bar\alpha_{t-1}}{K}\Bigr]\odot
\Bigl[\alpha_t\,x_t+\tfrac{1-\alpha_t}{K}\Bigr],
\label{eq:antidif_posterior}
\end{equation}
\chg{renormalised over the $K$ categories, where $\alpha_t$ and $\bar\alpha_{t-1}$ are the
single-step and cumulative retention probabilities of AntiDIF's forward-noising schedule. The
first bracket is the predicted \chg{denoised} distribution noised forward to $t-1$ and the second is what
the current state implies after one forward step; the whole of $\hat p_{0,t}$ therefore
contributes.} We take $x_{t-1}$ as this posterior's position-wise mode.
For the differentiable FlashTAP call, we form a soft sequence
\begin{equation}
z_{ti}=
\begin{cases}
\operatorname{softmax}(\ell_{ti}/T_s), & i\in\mathcal{F},\\
x_{0i}, & i\in\mathcal{C},
\end{cases}
\qquad T_s=1,
\label{eq:antidif_soft_sequence}
\end{equation}
map its 20-amino-acid probabilities to the ABtokenizer 26-vocabulary with a fixed permutation
$\Pi$, and score $\Pi z_t$ on $B$. Metric $m$'s exceedance is its standard-deviation-normalised
signed distance past its target,
\begin{equation}
\varepsilon_m(z_t)=\frac{s_m\{h_m(\Pi z_t,B)-\tau_m\}}{\sigma_m},
\label{eq:antidif_exceedance}
\end{equation}
positive when $m$ \rev{is past its target}, and the loss is the sum of four soft hinges on those exceedances,
\begin{equation}
R_t=\sum_m \frac{1}{\beta}\,
\operatorname{softplus}\!\left[\beta\,\varepsilon_m(z_t)\right],
\quad
\begin{gathered}
s_m=(+1,+1,+1,-1),\\
\sigma_m=(17.1,0.559,0.600,5.97),\quad \beta=5,
\end{gathered}
\label{eq:antidif_risk}
\end{equation}
for $m=(\mathrm{PSH,PPC,PNC,SFvCSP})$, where $h_m$ is FlashTAP's prediction for metric $m$, $s_m$
is the direction that counts as flagged, $\sigma_m$ is the metric's standard deviation across
FlashTAP's own predictions, and $\beta$ sets the sharpness of the hinge. The targets $\tau_m$ are the FlashTAP-calibrator
crossings that allocate a joint $P(\mathrm{any\ flag})=0.05$ equally across the four metrics:
each crossing has $p_m=1-(1-0.05)^{1/4}$. FlashTAP weights remain frozen; gradients flow only
to $\ell_t$. This guidance loss penalises high PSH only. Classical-TAP evaluation remains
two-sided and also flags PSH below 110.88. 

\rev{We do not steer away from low PSH because no native in the 34-antibody panel has low PSH; all
16 native PSH flags are high (lowest native PSH 140.8). PSH is also the metric on which FlashTAP and
classical TAP agree least, so we do not expect this choice to change the classical-TAP evaluation.}

For each framework position, we compute $g_{ti}=\nabla_{\ell_{ti}}R_t$ and apply the
implementation's per-position normalisation and descent update,
\begin{equation}
\widetilde g_{ti}=\frac{g_{ti}}{\lVert g_{ti}\rVert_2+10^{-6}}
-\operatorname{mean}_{a=1}^{20}
\left[\frac{g_{ti,a}}{\lVert g_{ti}\rVert_2+10^{-6}}\right]\mathbf{1},
\qquad
\ell'_{ti}=\ell_{ti}-\lambda\widetilde g_{ti},
\quad i\in\mathcal{F}.
\label{eq:antidif_guidance}
\end{equation}
CDR logits are not changed. We recompute $\hat p_{0,t}$ and the reverse posterior from the guided
logits $\ell'_t$ in the same way, and take $x_{t-1}$ as its mode; at the final decode, CDR
identities are set exactly to $x_{0,\mathcal{C}}$.

\paragraph{Argmax evaluation protocol.}
For the main-text comparison, the reverse-diffusion transition used the posterior
mode at every step rather than the model's Gumbel-max categorical sampler. Thirty
seeded outputs were generated per antibody and setting, and the minimum-risk output
under FlashTAP was selected before classical-TAP, IgLM and RMSD evaluation.

\FloatBarrier

\section{De novo design: supplementary methods and results}
\label{sec:supp_denovo}

\subsection{Pipeline and guidance setup}

The reported de novo comparison uses scFv designs against PD-L1 (hotspots A37/A39/A41/A96/A98) and IL-3 (A23/A25/A26/A31/A40/A104). The scaffold comprises a 120-residue heavy variable domain, a 15-residue linker and a 107-residue light variable domain.

We follow the Germinal hallucination schedule \citep{mille-fragoso_efficient_2026}: 60 logits steps, 35 softmax steps and 10 search steps. \rev{Each trajectory first passes AlphaFold confidence gates during hallucination; those that pass are co-folded with Protenix and checked by the initial filter;} passing trajectories undergo AbMPNN CDR redesign (up to four candidates), followed by Protenix and the final filter.

For the guided setting, Germinal first combines the AlphaFold-derived structural gradient with the
AbLang sequence gradient using PCGrad and retains the two projected components. The FlashTAP
gradient is norm-matched to the merged host gradient, after which all three components are
reprojected jointly with three-way PCGrad as in Equation~\ref{eq:intro_denovo}; the final sequence
gradient is normalised before the update. The
FlashTAP loss is $R_t$ from Equation~\ref{eq:antidif_risk}, with all four metrics and soft-hinge sharpness
$\beta=5$, \rev{but normalised by FlashTAP's own training standard deviations (19.97, 0.635, 0.711 and
6.296) instead of the $\sigma_m$ of that equation.} Its targets allocate
$P_{\mathrm{any}}=0.05$ equally across metrics. The implemented FlashTAP scale ramps from 0 to
0.15 during the logit stage and is 0.3 in the softmax stage\rev{; the final search stage is
gradient-free, so guidance does not act there}. The FlashTAP reference
structure is refreshed every ten steps. Baseline and guided settings otherwise use the same target,
scaffold, \rev{CDR lengths} and filters.

\subsection{Evaluation cohort and statistical unit}

\chg{For the final de novo evaluation, we used selection seed 20260826 to sample 100 completed
trajectory attempts independently for each combination of target (PD-L1 or IL-3) and setting
(baseline or +FlashTAP) from the eligible, quality-corrected run pools.} We use
\emph{parent} for the pre-AbMPNN sequence and structure from one hallucination trajectory and
\emph{child} for each AbMPNN CDR-redesigned sequence derived from it. We retained all terminal
outcomes for pipeline attrition and all 464 AbMPNN candidates, including six accepted designs.
We classical-TAP-scored all 400 parents, including trajectories that stopped before AbMPNN. The
trajectory is the unit of analysis; scoreability and pipeline attrition are reported separately.
The parent-to-child analysis is conditional on reaching AbMPNN, and child outcomes are averaged
within parent before setting-level comparisons to avoid pseudoreplication from correlated siblings.
Intervals use an unstratified parent-level cluster bootstrap. The four TAP metrics and persisted
Germinal hallucination metrics (pLDDT, pTM, interface pTM, interface PAE, PAE, loss and
language-model log likelihood) are descriptive secondary outcomes; the latter are internal
optimisation-stage scores rather than independent co-fold validation.

\subsection{Stage-resolved supplementary outcomes}
\rev{Table~\ref{tab:germinal_parent_all} gives the unconditional parent-stage comparison, and Table~\ref{tab:germinal_parent_child} the conditional parent-to-child changes for the 116 trajectories reaching AbMPNN.}

\rev{The percentages in Figure~\ref{fig:denovo_tap} are conditional on reaching each stage. Fewer guided parents reached AbMPNN, although the difference was not significant (Fisher $p=0.19$ for PD-L1 and $p=0.39$ for IL-3). Table~\ref{tab:germinal_absolute} gives the corresponding absolute counts. Because AbMPNN erodes the guidance gain, the child-stage counts reflect that erosion rather than the hallucination step that guidance acts on. In the larger seed-matched PD-L1 run of Appendix~\ref{sec:pdl1_seeded210}, initial-filter survival was equal (99 against 100 parents). Guidance gave 286 TAP-clean children against 236 before repair.}

\begin{table}[!ht]
\revcolor\revcaption
\caption{TAP-clean designs behind Figure~\ref{fig:denovo_tap}, as counts over the designs present
at each stage.}
\label{tab:germinal_absolute}
\centering
\small
\begin{tabular}{llrr}
\toprule
Target & Stage & Baseline & +FlashTAP guidance \\
\midrule
PD-L1 & All parents      & 46/100 & 76/100 \\
      & Reached AbMPNN   & 18/42  & 24/32 \\
      & AbMPNN children  & 90/168 & 89/128 \\
\addlinespace
IL-3  & All parents      & 34/100 & 63/100 \\
      & Reached AbMPNN   & 6/24   & 13/18 \\
      & AbMPNN children  & 53/96  & 31/72 \\
\bottomrule
\end{tabular}
\end{table}
\FloatBarrier

\begin{table}[!ht]
\caption{Unconditional classical-TAP outcomes for the 400 selected pre-AbMPNN Germinal trajectories.
Values are means over 100 trajectories per target and setting \rev{(200 for the pooled rows)}; lower PSH/PPC/PNC and higher SFvCSP
are favourable. \chg{* denotes a difference from the same target's baseline at $p<0.05$ by a
permutation test on the difference in means, Holm-adjusted across the 15 comparisons in the
table. Trajectories are independent, so this test is unpaired.}}
\label{tab:germinal_parent_all}
\centering
\scriptsize
\begin{tabular}{llrrrrr}
\toprule
Target & Setting & Flags & PSH & PPC & PNC & SFvCSP \\
\midrule
PD-L1 & Baseline & 0.72 & 142.10 & 0.945 & 1.570 & 1.99 \\
PD-L1 & +FlashTAP & 0.29* & 130.03* & 0.516* & 0.868* & 3.39 \\
IL-3 & Baseline & 1.00 & 139.39 & 1.242 & 1.673 & 0.56 \\
IL-3 & +FlashTAP & 0.42* & 131.46* & 0.835* & 0.946* & 4.58* \\
Pooled & Baseline & 0.86 & 140.74 & 1.094 & 1.621 & 1.27 \\
Pooled & +FlashTAP & 0.36* & 130.75* & 0.676* & 0.907* & 3.99* \\
\bottomrule
\end{tabular}
\end{table}

\begin{table}[!ht]
\caption{Persistence of the Germinal TAP signal after AbMPNN redesign. Values are mean changes in
total classical-TAP flags from each pre-redesign trajectory to the mean of its derived children;
negative values indicate fewer flags in the mean child than in its parent, while positive values
indicate more flags after redesign. \chg{* denotes a difference from baseline at $p<0.05$
(permutation test over parents, Holm-adjusted across the three rows); the PD-L1 difference is
not significant.}}
\label{tab:germinal_parent_child}
\centering
\small
\begin{tabular}{lrrr}
\toprule
Target & Baseline & +FlashTAP & Difference \\
\midrule
PD-L1 & $-0.143$ & $+0.086$ & $+0.229$ \\
IL-3 & $-0.615$ & $+0.403$ & $+1.017$* \\
Pooled & $-0.314$ & $+0.200$ & $+0.514$* \\
\bottomrule
\end{tabular}
\end{table}

\FloatBarrier

\subsection{\chg{GRCR repair of Germinal children: filter-metric cost}}
\label{sec:supp_grcr_children}

\rev{We paired repair with Germinal and not with AntiDIF because only Germinal redesigns the CDRs after guidance, which erodes the gain. We applied GRCR to all 464 AbMPNN children, restricted to the non-interface CDR positions AbMPNN was allowed to redesign, and rescored the repaired sequences with classical TAP.}

\rev{Repair cleared most of the residual burden in every group. For IL-3, it also restored the guidance advantage that CDR redesign had removed. The guided IL-3 children fell from 0.681 to 0.056 mean flags (43\% to 94\% clean), and the guided PD-L1 children fell from 0.398 to 0.078 (70\% to 92\% clean). Repaired baseline children had 0.240 and 0.173 mean flags, so after repair the guided setting is ahead in both targets.}

\begin{figure*}[t]
\centering
\includegraphics[width=\textwidth]{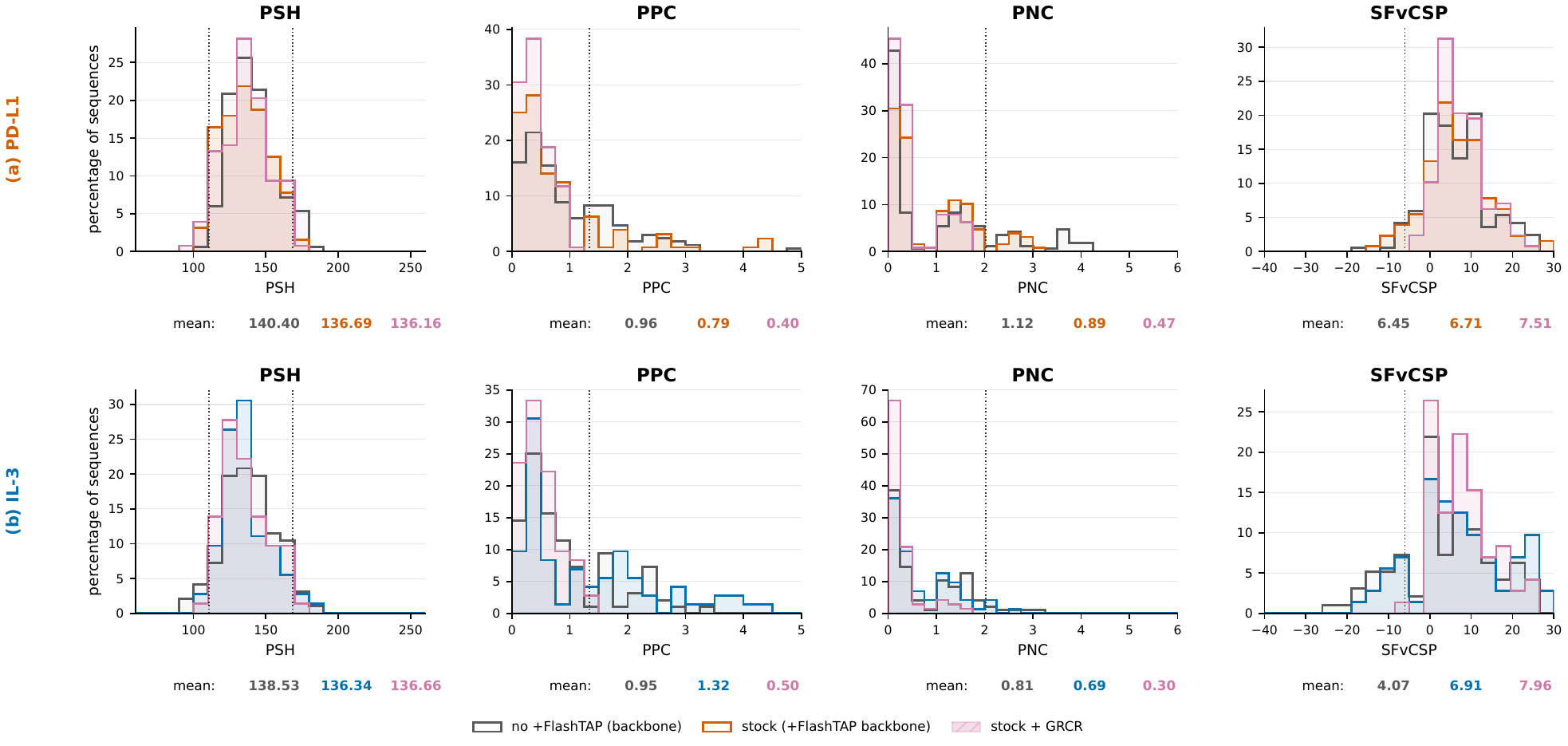}
\caption{\chg{Classical-TAP metric distributions for post-AbMPNN children, (a) PD-L1 and (b)
IL-3: no-FlashTAP backbone (grey), stock +FlashTAP-backbone children (solid colour), and
stock + GRCR (hatched). Histograms show the percentage of sequences within each cohort. Cohort
sizes are PD-L1 baseline $n=168$ and stock/GRCR $n=128$, and IL-3 baseline $n=96$ and stock/GRCR
$n=72$. Dotted lines mark the canonical unflagged/amber boundaries; mean values for each setting are
printed below each panel in matching colour.}}
\label{fig:grcr_dev_dist}
\end{figure*}

\rev{PPC accounts for most of the gain. Of its 121 flagged metrics, 114 became unflagged, against 41 of 52 for PNC and 36 of 39 for SFvCSP. PSH barely moved (39 against 41). Figure~\ref{fig:grcr_dev_dist} shows the corresponding metric distributions against the unrepaired children and the no-FlashTAP-backbone baseline.}

\begin{figure*}[t]
\centering
\includegraphics[width=\textwidth]{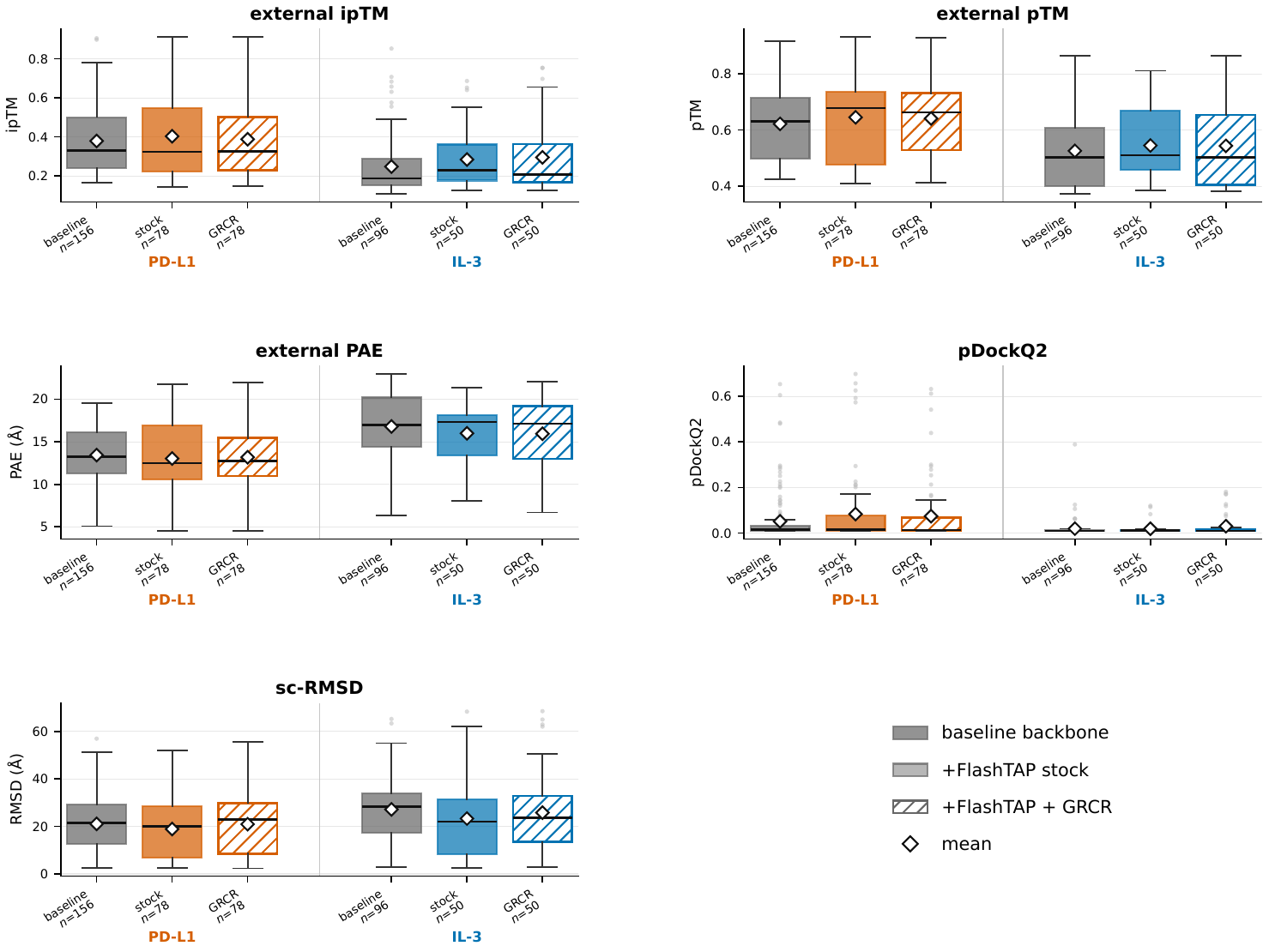}
\caption{\chg{Protenix final-filter metrics for complete-case no-FlashTAP-backbone children and
guided-derived children before and after GRCR. Stock and GRCR are paired and restricted to
sequences actually changed by GRCR (PD-L1 $n=78$ pairs; IL-3 $n=50$ pairs). Baseline distributions
are unpaired context (PD-L1 $n=156$; IL-3 $n=96$). Boxes show medians and quartiles, whiskers extend
to 1.5 times the interquartile range, and diamonds denote means. Lower PAE and sc-RMSD and higher
ipTM, pTM and pDockQ2 are favourable.}}
\label{fig:v4_filter_boxplot}
\end{figure*}

\rev{Among guided-derived children whose sequence GRCR changed and for which both co-folds completed, effects on the co-folding metrics were small relative to their broad distributions and differed by target. Mean binder self-consistency RMSD (sc-RMSD, defined below) rose by 2.0\,\AA{} for PD-L1 and 2.5\,\AA{} for IL-3 (Table~\ref{tab:cofold_deltas}), but the median paired changes were only 0.21 and 1.11\,\AA{}, so a few large shifts drive the means (Figure~\ref{fig:v4_filter_boxplot}).}

\rev{Figure~\ref{fig:v4_filter_boxplot} reports Protenix co-folding final-filter metrics for the guided-derived children whose sequences GRCR changed and whose stock and repaired co-folds both completed. Binder self-consistency RMSD (sc-RMSD) is the binder RMSD between the hallucinated and Protenix structures after aligning their target chains. Complete-case no-FlashTAP-backbone children are included as unpaired context.}

\rev{Across the 128 pairs, GRCR left co-folded ipTM unchanged on average. The median paired change was $+0.001$ (Wilcoxon $p=0.62$). Individual designs moved both ways; 28 lost more than 0.1 ipTM and 21 gained more than 0.1. Of the 11 PD-L1 children with stock ipTM of at least 0.7, three fell below 0.7 after repair. Table~\ref{tab:cofold_deltas} gives every co-folding filter metric before and after repair.}

\begin{table}[t]
\revcolor\revcaption
\caption{Protenix co-folding metrics before (stock) and after GRCR for the guided-derived children
whose sequence GRCR changed. Values are means, marked by diamonds in Figure~\ref{fig:v4_filter_boxplot};
$p$ is a two-sided paired Wilcoxon test over all 128 pairs. $\uparrow$: higher is better;
$\downarrow$: lower is better. No change is significant.}
\label{tab:cofold_deltas}
\centering
\small
\setlength{\tabcolsep}{4pt}
\begin{tabular}{lrrrrr}
\toprule
& \multicolumn{2}{c}{PD-L1 ($n=78$)} & \multicolumn{2}{c}{IL-3 ($n=50$)} & \\
\cmidrule(lr){2-3}\cmidrule(lr){4-5}
Metric & Stock & GRCR & Stock & GRCR & $p$ \\
\midrule
ipTM $\uparrow$            & 0.40  & 0.39  & 0.28  & 0.30  & 0.62 \\
pTM $\uparrow$             & 0.65  & 0.64  & 0.55  & 0.54  & 0.43 \\
PAE (\AA) $\downarrow$     & 13.0  & 13.2  & 16.0  & 15.9  & 0.50 \\
pDockQ2 $\uparrow$         & 0.083 & 0.074 & 0.019 & 0.030 & 0.62 \\
sc-RMSD (\AA) $\downarrow$ & 18.9  & 20.9  & 23.3  & 25.8  & 0.12 \\
\bottomrule
\end{tabular}
\end{table}

Table~\ref{tab:pdl1_grcr_pairs} traces the five PD-L1 designs that cleared the full 14-gate
filter in either setting back to their paired counterpart (Designs A and B are independent
parents\rev{, B from the baseline setting}; C1--C3 are three CDR-redesign variants of one shared parent). \rev{GRCR's
classical-TAP outcome is consistent across all five pairs. The repaired sequence never
carries more flags than its stock counterpart, and in every case reaches zero. Its effect
on binding is not consistent. For the three designs that passed the gate as stock (A, B and
C2), GRCR's mutations collapse the co-folded interface (ipTM 0.89$\to$0.24, 0.90$\to$0.16 and
0.89$\to$0.17) even though the flag is cleared. For the other two (C1 and C3), the stock
sequence fails the gate (ipTM 0.55 and 0.22) and repair rescues it into an accepted,
TAP-clean design (ipTM 0.88 and 0.91). This small-$n$ view indicates that GRCR's
developability gain is reliable, but whether binding survives depends on the specific
mutated positions, not on the repair step itself.}

\begin{table}[t]
\caption{Paired stock/GRCR classical TAP and co-folding outcomes for the five PD-L1 designs
in which either setting passed the full 14-gate filter. A and B are independent parents\rev{, B from
the baseline setting}; C1--C3 are three CDR-redesign variants of one shared parent. Bold marks the
accepted setting.}
\label{tab:pdl1_grcr_pairs}
\centering
\small
\begin{tabular}{llrrrrrr}
\toprule
Design & Setting & PSH & PPC & PNC & SFvCSP & Flags & ipTM \\
\midrule
A  & \textbf{stock} & 105.5 & 0.55 & 0.49 & $-7.79$ & 2 & \textbf{0.886} \\
   & GRCR    & 131.1 & 0.37 & 0.04 & 8.61 & 0 & 0.241 \\
B  & \textbf{stock} & 127.0 & 1.16 & 2.47 & $-6.00$ & 1 & \textbf{0.901} \\
   & GRCR    & 126.5 & 0.25 & 1.18 & 10.0 & 0 & 0.162 \\
C1 & stock & 112.6 & 1.39 & 1.70 & 4.51 & 1 & \rev{0.555} \\
   & \textbf{GRCR} & 119.1 & 0.39 & 1.12 & 8.61 & 0 & \textbf{\rev{0.878}} \\
C2 & \textbf{stock} & 160.5 & 1.94 & 1.57 & 15.81 & 1 & \textbf{\rev{0.894}} \\
   & GRCR & 166.5 & 0.76 & 1.17 & 12.71 & 0 & \rev{0.166} \\
C3 & stock & 118.8 & 1.79 & 1.70 & 8.61 & 1 & \rev{0.216} \\
   & \textbf{GRCR} & 156.2 & 0.57 & 1.58 & 8.61 & 0 & \textbf{\rev{0.911}} \\
\bottomrule
\end{tabular}
\end{table}

GRCR's mutable set already excludes AbMPNN's own interface-contact positions, so the
binding collapse seen in Designs A, B \rev{and C2} is not a direct
hotspot substitution\rev{. It is more likely an indirect effect of a change next to the CDRs on
loop conformation elsewhere in the paratope.} A tighter exclusion radius around the
\rev{AlphaFold-Multimer}-identified hotspot residues within GRCR's already-restricted editable set
could plausibly reduce this residual sensitivity further, at the cost of a smaller mutable
set to search.

\FloatBarrier

\begingroup
\chgcolor
\subsection{Seed-matched PD-L1 validation of guidance and GRCR}
\label{sec:pdl1_seeded210}

We analysed the first 210 seed indices completed by both PD-L1 settings. This fixed cohort contains
210 parent trajectories per setting; 99 baseline and 100 guided parents passed the initial filters,
each producing four AbMPNN children. All 1,443 unique sequences in the comparison were scoreable by
classical TAP. Figure~\ref{fig:pdl1_seeded210} shows the flag distribution at each stage and
Table~\ref{tab:pdl1_seeded210_stages} the corresponding counts and means. The initial-filter
stage contains unchanged parent sequences and is therefore a survivor subset, not a second
sequence-generation step. Child-level paired tests average the four
siblings within each seed so that every parent contributes one observation.

\begin{figure*}[t]
\chgcolor
\chgcaption
\centering
\includegraphics[width=\textwidth]{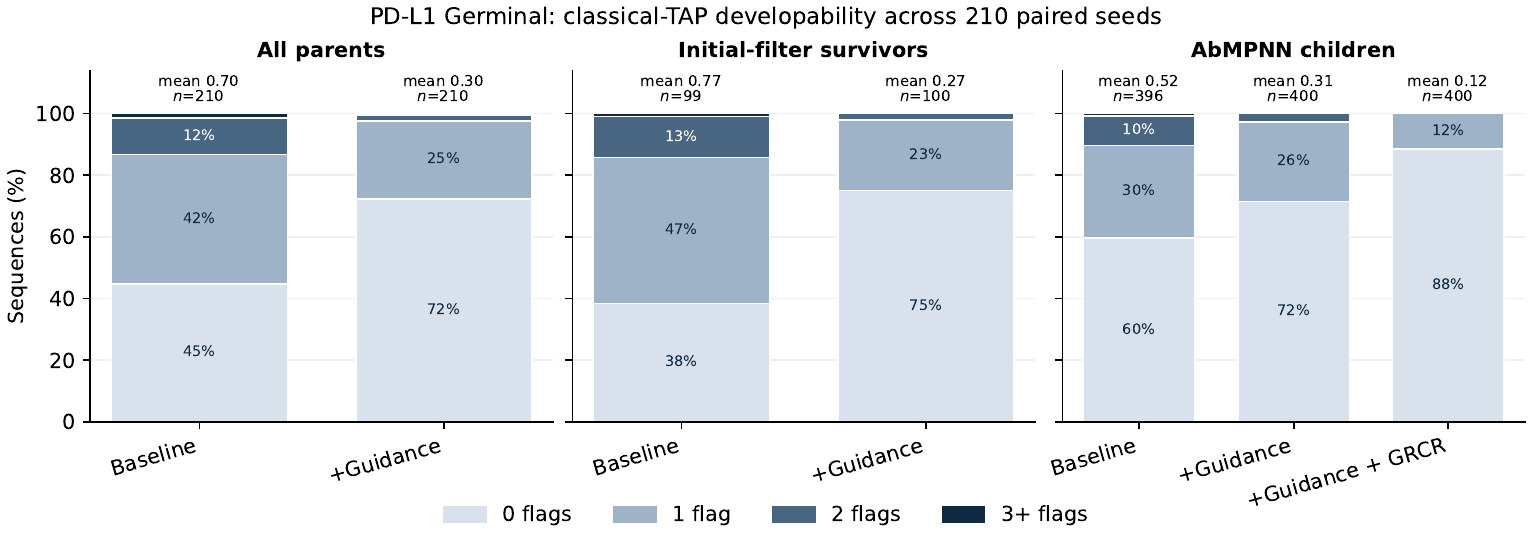}
\caption{Classical-TAP developability across the 210-seed PD-L1 cohort. Bars show the percentage of
sequences carrying zero, one, two or at least three flags; labels give the arm-wide mean flag count
and cohort size. The initial-filter bars are arm-specific survivor cohorts. AbMPNN produced four
children per surviving parent, and GRCR was applied to the guided children. Paired significance
tests, including the 50-seed intersections at the survivor and child stages, are reported in
Table~\ref{tab:pdl1_seeded210_tests}.}
\label{fig:pdl1_seeded210}
\end{figure*}

\begin{table}[t]
\chgcolor
\chgcaption
\caption{Stage-resolved classical-TAP outcomes in the 210-seed PD-L1 cohort. Counts and means use
all available members of each arm at that stage.}
\label{tab:pdl1_seeded210_stages}
\centering
\scriptsize
\setlength{\tabcolsep}{3pt}
\begin{tabular}{llrrrr}
\toprule
Stage & Setting & Seeds & Sequences & Mean flags & TAP-clean \\
\midrule
All parents & Baseline & 210 & 210 & 0.700 & 94/210 \\
 & +Guidance & 210 & 210 & 0.305 & 152/210 \\
Initial-filter survivors & Baseline & 99 & 99 & 0.768 & 38/99 \\
 & +Guidance & 100 & 100 & 0.270 & 75/100 \\
AbMPNN children & Baseline & 99 & 396 & 0.515 & 236/396 \\
 & +Guidance & 100 & 400 & 0.312 & 286/400 \\
 & +Guidance + GRCR & 100 & 400 & 0.115 & 354/400 \\
\bottomrule
\end{tabular}
\end{table}

\begin{table*}[t]
\chgcolor
\chgcaption
\caption{Paired classical-TAP flag comparisons. Child outcomes are averaged within seed. Asterisks
mark two-sided paired Wilcoxon tests with $p<0.05$. The initial-filter and post-AbMPNN guidance
comparisons use the 50 seeds reaching AbMPNN in both settings.}
\label{tab:pdl1_seeded210_tests}
\centering
\scriptsize
\setlength{\tabcolsep}{4pt}
\begin{tabular}{lrrrr}
\toprule
Comparison & Seeds & Left & Right & Difference \\
\midrule
Parent guidance & 210 & 0.700 & 0.305 & $-0.395^{*}$ \\
Initial-filter guidance & 50 & 0.780 & 0.220 & $-0.560^{*}$ \\
Post-AbMPNN guidance & 50 & 0.570 & 0.265 & $-0.305^{*}$ \\
GRCR of guided children & 100 & 0.312 & 0.115 & $-0.198^{*}$ \\
Baseline vs. guidance + GRCR children & 50 & 0.570 & 0.115 & $-0.455^{*}$ \\
\bottomrule
\end{tabular}

\vspace{2pt}
\footnotesize Paired Wilcoxon $p$ values, in row order: $1.85\times10^{-9}$,
$2.85\times10^{-4}$, $1.21\times10^{-3}$, $4.25\times10^{-7}$ and
$8.34\times10^{-6}$.
\end{table*}

Guidance reduced mean flags by 56.5\% across all paired parents. The difference narrowed after
AbMPNN redesign, from 0.560 flags among the 50 shared initial-filter survivors to 0.305 among their
mean children, but remained significant. GRCR reduced the guided children by a further 63.2\%, and
the combined setting carried 0.455 fewer mean flags than baseline on the shared 50-seed child
cohort. Thus AbMPNN attenuated rather than erased the guidance advantage in this larger PD-L1 run,
and post-hoc repair strengthened it.

\begingroup\revcolor
\paragraph{Repairing baseline children.} To ask whether guidance adds anything once repair is applied, we also applied GRCR to the baseline children. Over the 45 seeds whose four children were available in both settings, Table~\ref{tab:four_arm} shows that guidance alone cleared more children than the baseline. After GRCR, however, the two settings were equally clean (paired Wilcoxon $p=0.73$ on per-seed means). At the child-sequence level, repair therefore carries most of the developability gain. Protenix co-folding was not rerun for the repaired baseline children. The comparison covers sequence developability, not acceptance.\endgroup

\begin{table}[!ht]
\revcolor\revcaption
\caption{Classical-TAP outcomes for the AbMPNN children of the 45 seeds shared by both settings,
with and without GRCR (180 children per row). Paired tests use per-seed means over the four
children.}
\label{tab:four_arm}
\centering
\small
\begin{tabular}{lrrr}
\toprule
Setting & Total flags & Mean flags & TAP-clean \\
\midrule
Baseline          & 100 & 0.556 & 104/180 \\
Baseline + GRCR   & 21  & 0.117 & 159/180 \\
\addlinespace
+Guidance         & 49  & 0.272 & 135/180 \\
+Guidance + GRCR  & 19  & 0.106 & 161/180 \\
\bottomrule
\end{tabular}
\end{table}

\begin{table*}[t]
\chgcolor
\chgcaption
\caption{Classical-TAP outcomes among designs passing all final Germinal filters within the
210-seed cohort. The MWU row gives two-sided Mann--Whitney U tests comparing the independent
accepted-design distributions; $^*$ marks $p<0.05$.}
\label{tab:pdl1_seeded210_accepted}
\centering
\small
\begin{tabular}{lrrrrrrr}
\toprule
Setting & Accepted & Mean flags & TAP-clean & PSH & PPC & PNC & SFvCSP \\
\midrule
Baseline & 23 & 0.304 & 17/23 & 133.58 & 0.636 & 0.676 & 4.94 \\
+Guidance + GRCR & 34 & 0.000 & 34/34 & 134.86 & 0.345 & 0.502 & 4.36 \\
MWU $p$ & --- & $0.0019^{*}$ & --- & 0.826 & 0.116 & 0.814 & 0.890 \\
\bottomrule
\end{tabular}
\end{table*}

\begin{table*}[t]
\chgcolor
\chgcaption
\caption{Mean final-filter metrics among the arm-specific accepted designs in
Table~\ref{tab:pdl1_seeded210_accepted}. Higher ipTM, pLDDT, pTM and pDockQ2 and lower PAE and
sc-RMSD are favourable. LM LL is the Germinal language-model score. The MWU row gives two-sided
Mann--Whitney U tests; $^*$ would mark $p<0.05$.}
\label{tab:pdl1_seeded210_filters}
\centering
\small
\begin{tabular}{lrrrrrrr}
\toprule
Setting & ipTM & pLDDT & pTM & PAE & pDockQ2 & sc-RMSD & LM LL \\
\midrule
Baseline & 0.835 & 0.897 & 0.891 & 5.83 & 0.535 & 3.62 & $-1.199$ \\
+Guidance + GRCR & 0.839 & 0.898 & 0.891 & 5.73 & 0.543 & 3.45 & $-1.199$ \\
MWU $p$ & 0.839 & 0.974 & 0.981 & 0.631 & 0.521 & 0.358 & 0.776 \\
\bottomrule
\end{tabular}
\end{table*}

Among final accepted designs, the combined setting was TAP-clean in 34/34 cases, compared with
17/23 for baseline, and carried significantly fewer flags (Mann--Whitney U $p=0.0019$), while none
of the reported structure and filtering metrics differed significantly
(Table~\ref{tab:pdl1_seeded210_filters}). These tests compare the
independent outputs of the two complete pipelines; the paired child-level comparisons in
Table~\ref{tab:pdl1_seeded210_tests} isolate the developability effect on shared seeds.

\FloatBarrier
\endgroup

\end{document}